\documentclass[letterpaper, 10pt, conference]{ieeeconf}
\IEEEoverridecommandlockouts
\usepackage[T1]{fontenc}
\usepackage{amsmath,amssymb,amsfonts}
\usepackage{bm}
\usepackage{siunitx}
\usepackage{graphicx}
\usepackage{booktabs}      
\usepackage{multirow}
\usepackage{array}
\usepackage{url}
\usepackage{cite}
\usepackage{balance}       
\usepackage{subcaption}   
\usepackage{makecell}
\usepackage{float}

\newtheorem{problem}{Problem}
\newtheorem{proposition}{Proposition}

\newtheorem{example}{Example}

\newtheorem{theorem}{Theorem}
\newtheorem{definition}{Definition}

\usepackage{tikz}
\usepackage{tikz-3dplot}
\usetikzlibrary{arrows.meta, positioning, calc, decorations.markings, decorations.pathreplacing, patterns}

\usepackage[ruled,vlined]{algorithm2e}
\usepackage[hidelinks]{hyperref}

\AtBeginDocument{%
  \setlength{\abovedisplayskip}{5.2pt plus 2pt minus 1pt}%
  \setlength{\belowdisplayskip}{5.2pt plus 2pt minus 1pt}%
  \setlength{\abovedisplayshortskip}{0pt plus 2pt}%
  \setlength{\belowdisplayshortskip}{5.2pt plus 2pt minus 1pt}%
}

\title{Resilient Planning of Heterogeneous Robot Teams Under Signal Temporal Logic Specifications}

\author{Yibo Zhang, Naifu Zhang, Jinting Guan, Xiao Yu
    \thanks{This work was supported by the National Natural Science Foundation of China under Grants 62573368 and 62622318, and the Fujian Provincial Natural Science Foundation of China under Grant 2024J010013. (\sl {Corresponding author: Xiao Yu}) }
    \thanks{Yibo Zhang and Jinting Guan with the Department of Automation, Xiamen University, Xiamen, China (e-mail:
        {\tt zhangyibo1@stu.xmu.edu.cn; jtguan@xmu.edu.cn}).}%
	\thanks{Naifu Zhang is with the Department of Automation and the Institute of Artificial Intelligence, Xiamen University, Xiamen, China (e-mail:
        {\tt naifuzhang@stu.xmu.edu.cn}).}%
	\thanks{Xiao Yu is with the Key Laboratory of Multimedia Trusted Perception and Efficient Computing, Ministry of Education of China, and the Institute of Artificial Intelligence, Xiamen University, Xiamen, China (e-mail: {\tt xiaoyu@xmu.edu.cn}).}%
}

\begin{document}
\maketitle
	

\begin{abstract}
Online emergency-response missions necessitate heterogeneous robot teams to adapt to dynamic task arrivals and deletions under stringent temporal constraints while ensuring safety. However, directly solving the coupled task-allocation and trajectory-optimization problem is computationally intractable due to its inherent combinatorial complexity. This paper investigates the resilient planning problem for heterogeneous multi-robot teams subject to signal temporal logic (STL) specifications. We propose a hierarchical two-layer framework: at the mission level, a task planner updates robot queues by lexicographically minimizing temporal-relaxation (TR) metrics for bounded dwell-window shrinkage; at the execution level, a path planner guarantees inter-robot safety via a control barrier function (CBF)-based safety filter. The synergy between these layers enables real-time adaptation to safety-induced delays and dynamic mission updates. Simulation results demonstrate the efficacy and resilience of the proposed framework, achieving high budget-admissible task completion rates while maintaining collision-free execution.
\end{abstract}

\section{Introduction}
\label{sec:intro}


Heterogeneous robot teams have emerged as a pivotal research frontier. Representative applications include collaborative target tracking \cite{Gao2023SelfPlayEnabled}, cooperative sensing \cite{Brian2021Sensors, Cai2023EnergyAware}, and coordinated resource transportation \cite{Cardona2024CaTLResource}. Nevertheless, real-world deployment often requires these teams to operate under intricate formal specifications within highly dynamic environments. Existing planning methods tailored for primitive tasks are generally inadequate for such settings, particularly when missions involve long-horizon decision-making, multi-stage coordination, and tightly coupled task constraints.

Temporal logic provides a rigorous mathematical framework for specifying robotic missions with both logical and temporal requirements \cite{Yin2024FormalSurvey,ref13}. Among various formalisms, Linear Temporal Logic (LTL) has been extensively utilized for reactive high-level task planning in heterogeneous systems. For instance, \cite{Zhang2024ReactivePlanningCDC} developed a reactive framework for unexpected LTL tasks, while \cite{Li2025InterTaskVariableCapabilities} and \cite{Chen2025RealtimeReactive} addressed online task allocation and scalability for large-scale heterogeneous teams. However, LTL is inherently discrete-time and lacks the expressive power to describe continuous-time requirements. This limitation necessitates a shift toward more time-sensitive specification frameworks.


Signal Temporal Logic (STL) offers an effective formalism for describing tasks with strict continuous-time constraints and logical specifications \cite{Liu2025ZeroShotPlanningSTL}. Over the past decade, optimization-based STL planning has typically relied on encoding constraints into mixed-integer programs (MIP) within receding-horizon frameworks \cite{Maria2023RecedingHorizonSTL}. More recently, reactive STL planning has gained traction; for example, \cite{Yu2026STLCP} focused on safety-guaranteed planning in dynamic environments, and \cite{Buyukkocak2025ResilientPlanningSTL} proposed strategies for minimal temporal relaxation (TR) under infeasible deadlines. Despite these advances, a significant gap remains in effectively extending these reactive methods to heterogeneous multi-robot systems where task allocation and trajectory generation are deeply coupled.

In this paper, we address the challenge of heterogeneous robot teams subject to dynamic STL tasks. In this setting, task specifications, e.g., mission arrivals or deletions, evolve over time, requiring the team to reactively re-plan while satisfying underlying temporal and logical requirements. This problem is computationally demanding as it necessitates the simultaneous management of heterogeneous task allocation, safe multi-agent coordination, and real-time adaptation to evolving mission profiles, a combination that often renders centralized optimization-based methods intractable.

To overcome these challenges, this paper proposes a reactive hierarchical planning strategy for heterogeneous teams under dynamic STL specifications. The framework is decoupled into two layers: at the mission level, a TR-based task planner performs rapid queue updates to minimize deadline violations; at the execution level, a Control Barrier Function (CBF)-based safety filter ensures collision avoidance and provides feedback signals to trigger mission-level replanning. This hierarchical structures maintains resilience against both high-level mission changes and low-level safety disturbances.

The main contributions of this paper are stated as follows.
\begin{itemize}
    \item We formulate a dynamic STL-based joint task allocation and trajectory planning problem for heterogeneous robot teams, explicitly accounting for online task updates and potential temporal infeasibility.
    \item We develop a reactive, hierarchical architecture that seamlessly integrates mission-level TR-based queue updates with execution-level CBF-based safety filtering, ensuring both mission progress and collision avoidance.
    \item We provide a theoretical analysis of the framework, establishing the lexicographic optimality of the queue update rule within candidate sets, safety preservation under the CBF filter, and the computational efficiency of the reactive scheme compared to global replanning.
\end{itemize}

The remainder of this paper is organized as follows. Section~\ref{sec:pre} introduces preliminaries on STL and temporal relaxation. Section~\ref{sec:problem} formulates the online planning problem. Section~\ref{sec:opt_approach} presents the proposed reactive hierarchical framework. Section~\ref{sec:alg} provides the technical analysis of the algorithm. Section~\ref{sec:results} reports the extensive simulation results, and Section~\ref{sec:conclusion} concludes the paper.

\section{Preliminaries}
\label{sec:pre}

\subsection{Signal Temporal Logic (STL)}
Signal Temporal logic (STL) is used to formally specify the desired temporal and logical behaviors of the heterogeneous robots. An atomic predicate $\mu$ is characterized by a predicate function $h^\mu: \mathbb{R}^{dN} \rightarrow \mathbb{R}$ and is evaluated on the signal $x[k]$ as
\begin{equation}
        (x, k) \models \mu \iff h^\mu(x[k]) \ge 0.
\end{equation}

In this paper, we consider a specific STL fragment that is expressive enough to define the allocatable subtasks for heterogeneous teams: 
\begin{equation}
    \Phi ::= \mu \mid \Phi_1 \lor \Phi_2 \mid \mathbf{F}_{[a, b]} \Phi \mid \mathbf{G}_{[a, b]} \Phi,
\end{equation}
where $a, b \in \mathbb{Z}_{\ge 0}$ and $a \le b$.

We denote $(x, k) \models \Phi$ as the satisfaction of the specification $\Phi$ at time step $k$. Let $k \oplus [a, b] := \{k+a, k+a+1, \dots, k+b\}$ be the discrete-time interval. The boolean semantics of the temporal operators are defined as follows:
\begin{align}
    (x, k) \models \mathbf{F}_{[a, b]} \Phi &\iff \exists k' \in k \oplus [a, b] \text{ s.t. } (x, k') \models \Phi, \nonumber \\
    (x, k) \models \mathbf{G}_{[a, b]} \Phi &\iff \forall k' \in k \oplus [a, b], (x, k') \models \Phi.
    \label{eq:stl_boolean_semantics}
\end{align}

\subsection{Temporal Relaxation (TR)}
We retain interval-based temporal relaxation (TR)~\cite{ref10}, with smaller values indicating less relaxation. In the FG fragment used here, only the endpoints of the inner globally operator are relaxed; the outer finally interval is fixed. Unlike Boolean satisfaction, TR quantifies the fraction of dwell samples relinquished, allowing candidates with different service losses to be ranked on a normalized scale. The mission objectives first minimize the number of tasks exceeding the acceptance budget and then the worst-case relaxation.

For $\mathbf G_{[a,b]}\varphi$, let $|I_G|=b-a+1$ and $0<\gamma_G\leq1$. The nonnegative integers $\tau_G$ and $\tau_{\overline G}$ remove samples from the left and right endpoints, respectively. Define the feasible set
\begin{equation}
\begin{split}
\mathcal D_G(x,&k):=\bigl\{(\tau_G,\tau_{\overline G})\in\mathbb Z_{\geq0}^2: \tau_G,\tau_{\overline G}\leq\lfloor\gamma_G|I_G|/2\rfloor,\\
&\tau_G+\tau_{\overline G}\leq b-a, (x,k')\models\varphi\quad\forall k'\in\mathcal I_G[k]\bigr\},
\end{split}
\end{equation}
where $\mathcal I_G[k]=k\oplus[a+\tau_G,b-\tau_{\overline G}]$. The second constraint ensures a nonempty retained interval. The relaxation cost is
\begin{equation}
\begin{aligned}
&\tau(x,\mathbf G_{[a,b]}\varphi,k)\\
&\quad:=
\begin{cases}
\displaystyle\min_{(\tau_G,\tau_{\overline G})\in\mathcal D_G(x,k)}
\frac{\tau_G+\tau_{\overline G}}{\gamma_G|I_G|},
&\mathcal D_G(x,k)\ne\emptyset,\\
1,&\text{otherwise}.
\end{cases}
\end{aligned}
\label{eq:tr_globally_set}
\end{equation}
In particular, endpoints cannot be selected arbitrarily: the cost minimizes over all feasible pairs. For the fixed outer finally operator,
$
\tau(x,\mathbf F_{[a,b]}\Phi,k)
:=\min_{k'\in k\oplus[a,b]}\tau(x,\Phi,k'),$
and disjunction takes the minimum over its alternatives. We use $0\leq\bar\tau<1$: strict satisfaction has $\tau=0$, while $0<\tau\leq\bar\tau$ denotes acceptance after temporal relaxation, not satisfaction of the original formula. A score of $1$ is never accepted; it can mean either no feasible retained interval or a feasible interval exhausting the normalized tolerance. Thus it must not be identified exclusively with logical infeasibility. For $\mathbf G_{[0,h_m]}$, retaining $h'_m+1$ samples gives cost $(h_m-h'_m)/(\gamma_G(h_m+1))$, subject to the endpoint constraints above.

On a finite observed/predicted signal, only fully available retained intervals certify satisfaction. Missing samples are not treated as true; if no witness is available, the conservative score is $1$, which alone does not prove future infeasibility.

\section{Problem Formulation}
\label{sec:problem}

\subsection{Workspace and System Modeling}
\label{subsec:workspace_modeling}
We consider a team of $N$ heterogeneous robots, indexed by $\mathcal{R}=\{1,\dots,N\}$, operating in a workspace $\Omega \subset \mathbb{R}^2$. The discrete-time kinematic model for each robot $j \in \mathcal{R}$ is 
\begin{equation}
x_j[k+1] = x_j[k] + u_j[k], \quad \|u_j[k]\| \le v^{\max}_j \Delta t,
\label{eq:dynamics_problem_revised}
\end{equation}
where $k$ denotes the discrete-time step with sampling period $\Delta t$, $x_j[k] \in \mathbb{R}^2$ and $u_j[k] \in \mathbb{R}^2$ represent the position and control input, respectively, and $v^{\max}_j$ is the maximum speed. The Euclidean norm is denoted by $\|\cdot\|$.

The joint state of the robot team is defined as $x[k] := [x_1[k]^\top, \dots, x_N[k]^\top]^\top \in \mathbb{R}^{2N}$. We denote a finite joint trajectory segment by $x[k:H] = \{x[k], \dots, x[H]\}$, which is induced by the control sequence $u[k:H-1]$ through \eqref{eq:dynamics_problem_revised}, where $H \in \mathbb{Z}_{>0}$ is the planning horizon representing the terminal time step.

The robot team possesses a global set of skills $\mathcal{C}$. Each robot $j$ is equipped with a subset of skills $\mathcal{C}_j \subseteq \mathcal{C}$. We denote $\mathcal{R}_c := \{j \in \mathcal{R} \mid c \in \mathcal{C}_j\}$ as the set of skill-feasible robots for capability $c$. Within $\Omega$, we consider a finite collection of labeled regions $\mathcal{G} := \{G^A\}_{A \in \mathcal{A}}$, where $\mathcal{A}$ is the index set. Each region $\mathcal{G}^A \subseteq \Omega$ is defined as a disk $\mathcal{G}^A := \{x \in \Omega \mid \|x - g^A\| \le \rho^A\}$ with center $g^A \in \mathbb{R}^2$ and radius $\rho^A > 0$.

\subsection{Formal Task Specification}
\label{subsec:task_formulation}
The tasks are formally specified using STL. For each region $A \in \mathcal{A}$ and robot $j \in \mathcal{R}$, the atomic predicate $\mu_{A,j}$ is defined as
\begin{equation}
    (x_j, k) \models \mu_{A,j} \iff h_A(x_j[k]) \ge 0, 
\end{equation}
where $h_A(x_j[k]) := \rho^A - \|x_j[k] - g^A\|$. Each subtask has a target region $A_m$, required skill $c_m$, integer bounds $0\leq a_m\leq b_m$, and dwell parameter $h_m\geq0$. We distinguish the following two requirements.

\emph{Completion within a window.} The robot must perform $h_m+1$ consecutive in-region samples entirely within $[a_m,b_m]$, where $h_m\leq b_m-a_m$:
\begin{equation}
\phi_m:=\bigvee_{j\in\mathcal R_{c_m}}
\mathbf F_{[a_m,b_m-h_m]}\mathbf G_{[0,h_m]}\mu_{A_m,j}.
\label{eq:allocatable_subtask}
\end{equation}
Starting later than $a_m$ need not cause any relaxation, provided the complete dwell fits in the window.

\emph{Full-window coverage.} The robot remains in the region at every sample of $[a_m,b_m]$. Set $h_m=b_m-a_m$ and write
\begin{equation}
\phi_m:=\bigvee_{j\in\mathcal R_{c_m}}
\mathbf F_{[a_m,a_m]}\mathbf G_{[0,h_m]}\mu_{A_m,j}.
\label{eq:coverage_subtask}
\end{equation}
Here a late arrival removes samples from the left endpoint and an early departure removes samples from the right endpoint. Both losses enter \eqref{eq:tr_globally_set}; disjoint visits cannot be added together.

For compatibility with the existing numerical scenarios, we also retain the start-window form $\bigvee_{j\in\mathcal R_{c_m}}\mathbf F_{[a_m,b_m]}$ $\mathbf G_{[0,h_m]}\mu_{A_m,j}$. In that form $b_m$ bounds the nominal start, and the nominal terminal time is $b_m+h_m$; it is not a completion deadline. The implementation labels these forms \texttt{within}, \texttt{cover}, and \texttt{start}, respectively. Existing scenarios keep the \texttt{start} interpretation. Under two-sided G relaxation, the actual retained interval can begin after the outer F anchor, including after its upper bound. A hard actual-start deadline requires an additional restriction and is not imposed here.

All task bounds in the implementation use a fixed absolute mission clock. The formulas above are anchored at mission time zero; rolling replanning does not shift their deadlines. In subsequent online costs, $\tau(\cdot,\phi_m,k)$ denotes evaluation at decision time $k$ with those fixed task bounds and the certified consecutive execution prefix of the assigned head task appended to the prediction. A retained interval may not precede task activation. A zero dwell parameter still requires one in-region sample.

To ensure collision-free execution, robots must maintain a minimum separation distance:
\begin{equation}
    \|x_i[k] - x_j[k]\| \ge d_{ij},  \forall\, 1 \le i < j \le N,  
    \forall\, k \in \{1, \dots, H\},
\label{eq:safety constraint}
\end{equation}
where $d_{ij} := r_i + r_j$ is the sum of the radii of robots $i$, $j$.

\subsection{Task Queue and Nominal Trajectory}
\label{subsec:queue_nominal}
To manage task assignments, we maintain a set of task queues $\mathcal{Q}[k] := \{Q_j[k]\}_{j \in \mathcal{R}}$, where each robot's queue is an ordered sequence $Q_j[k] = (\phi_{j,1}, \dots, \phi_{j,N_j})$.

\begin{definition}[Queue-induced Nominal Trajectory]
\label{def:nominal_traj}
At replanning step $k$, let $Q_j[k]$ be the task queue for robot $j$, and let $g_{j,i}$ and $h_{j,i}$ denote the target center and dwell parameter of task $\phi_{j,i}$. Starting from $\hat x_j[k]=x_j[k]$, the nominal trajectory is generated by the discrete recursion
\begin{equation}
\label{eq:nominal_state}
\hat x_j[t+1]=\hat x_j[t]+\hat u_j[t],\qquad k\leq t<H.
\end{equation}
For a traveling head task, $\hat u_j[t]$ points toward $g_{j,i}$ and its length is the smaller of the remaining distance and $v_j^{\max}\Delta t$. It is zero during a counted dwell, when the queue is empty, or while a legacy start-window task waits for its lower bound. The other two task types may travel before their service window opens. The sampled release and expiration rules below determine when the next head is served; full nominal dwell is not assumed after a relaxed completion. The implementation parameter \texttt{H} counts future transitions, corresponding to terminal time $k+\texttt{H}$ in this notation.
The \textit{queue-induced joint nominal trajectory} is $\hat{x}[k:H] = (\hat{x}_1[k:H]^\top, \dots, \hat{x}_N[k:H]^\top)^\top$. Given a set of queue candidates $\hat{\mathcal{Q}}[k]$, the set of nominal trajectory candidates is $\hat{\mathcal{X}}[k:H] := \{ \hat{x}[k:H] \mid \exists\, \mathcal{Q}[k] \in \hat{\mathcal{Q}}[k] \}$.
\end{definition}

\begin{definition}[Robot Execution Status]
\label{def:robot_status}
The execution status $s_j[k]$ of robot $j$ at step $k$ is defined as:
\begin{equation}
s_j[k]\! = \!
\begin{cases} 
\texttt{done}, &\!\!\!\!\text{if}~Q_j[k] = \emptyset\!, \\
\texttt{doing}, &\text{if a counted head run is active},\\
\texttt{pre}, &\text{otherwise}.
\end{cases}
\label{eq:robot_status_definition}
\end{equation}
An active run consists of consecutive eligible in-region samples of the head task that have not yet triggered its release. Mere region membership before the service window does not start a run. A task $\phi_{j,1}$ is \textit{non-preemptive} while $s_j[k]=\texttt{doing}$; reaching the relaxation threshold releases the task rather than preempting it.
\end{definition}

\subsection{Problem Statement}
\label{subsec:problem_statement}
To quantify mission satisfaction, we define two hierarchical costs. The first, $\mathcal{J}_1$, counts subtasks exceeding the temporal relaxation tolerance $0\leq\bar{\tau}<1$:
\begin{equation}
\mathcal{J}_1(x[k:H]) := \sum_{m=1}^{M[k]} \mathbf{1}\!\left\{\tau(x[k:H], \phi_m, k) > \bar{\tau}\right\}.
\label{eq:J_1}
\end{equation}
The second, $\mathcal{J}_2$, evaluates the worst-case relaxation among active subtasks:
\begin{equation}
\mathcal{J}_2(x[k:H]) := \max_{1 \le m \le M[k]} \tau(x[k:H], \phi_m, k).
\label{eq:J_2}
\end{equation}

\begin{problem}[Ideal Planning]
\label{prob:ideal_problem}
Solve the following lexicographic minimization problem:
\begin{equation}
\label{eq:ideal_problem}
\begin{aligned}
\min_{u[k:H-1]}^{\mathrm{lex}} \quad & \big( \mathcal{J}_1(x[k:H]),\, \mathcal{J}_2(x[k:H]) \big) \\
\text{subject to}\quad & \text{dynamics \eqref{eq:dynamics_problem_revised} and safety constraint \eqref{eq:safety constraint}.}
\end{aligned}
\end{equation}
\end{problem}
\vspace{3pt}

Problem~\ref{prob:ideal_problem} is computationally intractable for real-time replanning due to its combinatorial complexity. To ensure tractability, we adopt a two-stage approach. Let the tracking cost between the executed and nominal trajectories be:
\begin{equation}
\mathcal{J}_3\big(x[k:H], \hat{x}[k:H]\big) := \sum_{t=k}^{H} \|x[t] - \hat{x}[t]\|^2.
\label{eq:J3_tracking}
\end{equation}

\begin{problem}[Practical Planning]
\label{prob:formal_problem}
Given a candidate set $\mathcal{S}(k) \subseteq \hat{\mathcal{X}}[k:H]$, solve:
\begin{subequations}
\label{eq:practical_all}
\begin{align}
&\!\!\!\!\!\hat{x}^\star[k:H] \in \arg\min^\mathrm{lex}_{\hat{x} \in \mathcal{S}(k)} \bigl(\mathcal{J}_1(\hat{x}[k:H]),\,\mathcal{J}_2(\hat{x}[k:H])\bigr), \!\!\!\!\!\!\!\label{eq:practical_nominal}\\
&\!\!\!\!\!u^\star[k:H-1] \in \arg\min_{u[k:H-1]} \mathcal{J}_3\bigl(x[k:H], \hat{x}^\star[k:H]\bigr), \!\!\!\!\!\!\!\label{eq:practical_execution}
\end{align}
\end{subequations}
subject to \eqref{eq:dynamics_problem_revised} and \eqref{eq:safety constraint}.
\end{problem}

\section{Method}
\label{sec:opt_approach}
First, we state the relationship between Problems~\ref{prob:ideal_problem} and~\ref{prob:formal_problem} as follows.

\begin{proposition}
For a selected nominal trajectory $\hat{x}^\star[k:H]\in \mathcal{S}[k]$, any feasible safe-execution solution $u^\star[k:H-1]$ to Problem~\ref{prob:formal_problem} is also a feasible solution to Problem~\ref{prob:ideal_problem}.
\end{proposition}
\begin{proof}
By Problem~\ref{prob:formal_problem}, the executed trajectory $x^\star[k:H]$ is induced by the control sequence $u^\star[k:H-1]$ through the system dynamics~\eqref{eq:dynamics_problem_revised}. Moreover, feasibility of the safe-execution stage implies that the safety constraint is satisfied along $x^\star[k:H]$. Since the applied control is generated by the CBF-QP, the input bound is also satisfied at each step. Therefore, $u^\star[k:H-1]$ satisfies the dynamics, input, and safety constraints of Problem~\ref{prob:ideal_problem}$,$ and thus is a feasible solution to Problem~\ref{prob:ideal_problem}.
\end{proof}

Then, we propose a reactive two-layer framework to solve Problem~\ref{prob:formal_problem}. The Task Planner manages robot task queues by lexicographically minimizing TR-based objectives $\mathcal{J}_1$ and $\mathcal{J}_2$ over nominal trajectories. The \emph{Path Planner} serves as a safety filter, using a Control Barrier Function (CBF)-based Quadratic Program (QP) to ensure collision avoidance. The layers are coupled through execution feedback: a lexicographic degradation under the same mission and queue invokes task-level assessment, followed by reallocation when the updated prediction exceeds the TR budget.

\begin{figure}[t]
		\centering
		\includegraphics[width=1.0\linewidth]{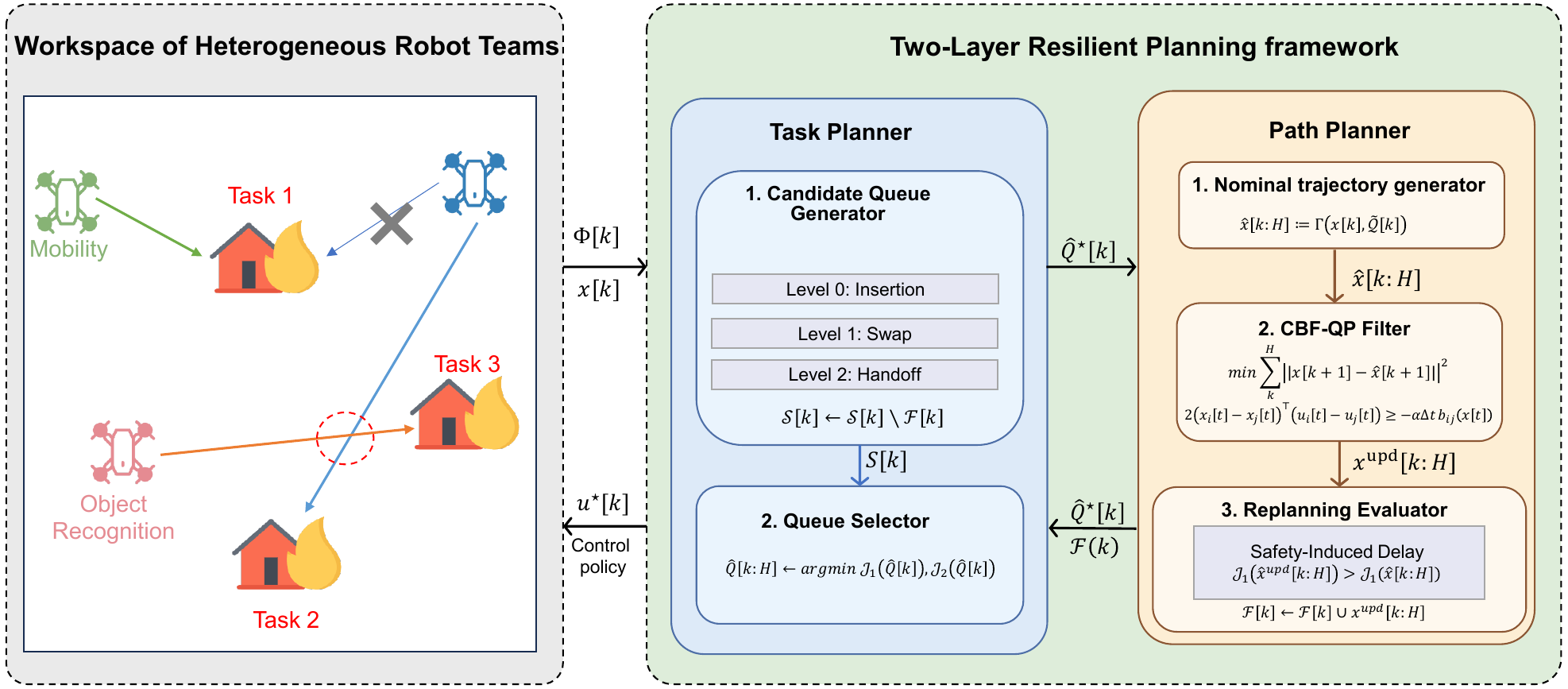}
		\caption{Overall framework.} 
		\label{fig:framework}
	\end{figure}
    
\subsection{Task Planner: Mission-level Reactive Reallocation}
\label{subsec:task_planner}
The task planner searches skill-feasible, non-preemptive queue updates and ranks them by $(\mathcal J_1,\mathcal J_2)$.
\paragraph{Replanning trigger}\label{par:replan_trigger}
Task arrivals and execution-feedback escalation (Section~\ref{subsubsec:esclation}) trigger planning. New tasks are processed sequentially in earliest-deadline-first (EDF) order, using $(b_m,b_m-h_m,m)$ as the ordering key. Feedback without arrivals reorders or reassigns existing tasks, without reinserting them.
\paragraph{Admissibility}
For queue $Q_j[k]$ of length $n_j$, a task may be assigned only to a robot with its required skill. An executing head is locked. The admissible positions are
\begin{equation}
\Pi_j[k]=
\begin{cases}
\{1,\ldots,n_j+1\},&s_j[k]\in\{\texttt{pre},\texttt{done}\},\\
\{2,\ldots,n_j+1\},&s_j[k]=\texttt{doing}.
\end{cases}
\label{eq:insert_positions_new}
\end{equation}
\paragraph{Candidate search}
Insertion assigns a new task, local swaps adjust queue order, and handoff redistributes service between skill-feasible robots. These operators provide a bounded neighborhood for online adaptation. Let $\mathcal U_L$ denote a generated pool and $\operatorname{Top}_{B_L}$ its best $B_L$ candidates under $(\mathcal J_1,\mathcal J_2)$; nominal travel distance breaks exact metric ties. Remaining insertion ties favor idle robots and shorter queues.

For each arrival, Level~0 enumerates admissible insertions. If its best candidate has $\mathcal J_1=0$, that queue is committed. Otherwise, Level~1 explores bounded adjacent swaps around violating tasks in the retained Level~0 queues. If needed, Level~2 explores handoffs from the best Level~1 queue. Handoff considers budget-violating tasks in deadline order; when none exist, it considers the $K$ highest-TR tasks. Executing heads remain locked. Each candidate is scored by a full rollout $\hat x=\Gamma(x[k],\widetilde{\mathcal Q})$ using the sampled release rule below. During sequential insertion, scoring includes assigned tasks and the current arrival.

Feedback search starts from the current queue and retains it when $\mathcal J_1=0$. Otherwise, it alternates Levels~1 and 2, accepting improving candidates. Unproductive search expands $R$ and $K$ up to their prescribed caps; the best incumbent is returned at termination. Candidate optimality refers to each selection from the evaluated, retained alternatives.

\begin{algorithm}[htbp]
\caption{\textsc{TaskPlanner}}
\label{alg:task_planner}
\DontPrintSemicolon
\SetKwInOut{Input}{Input}
\SetKwInOut{Output}{Output}
\Input{State and active tasks at $k$, queues $\mathcal Q$, new tasks $\mathcal M_{\rm new}$, memory $\mathcal F[k]$, $(B_0,B_1,B_2,R,K)$.}
\Output{Updated queues $\mathcal Q$.}
\ForEach{new task $m$ in EDF order}{
    $\mathcal S_0\leftarrow\operatorname{Top}_{B_0}(\text{admissible insertions of }m\text{ into }\mathcal Q)$\;
    \If{$\mathcal S_0=\varnothing$}{Leave $m$ unassigned; \textbf{continue}\;}
    $q\leftarrow\operatorname{best}(\mathcal S_0)$\;
    \If{$\mathcal J_1(q)>0$}{
        $\mathcal S_1\leftarrow\operatorname{Top}_{B_1}(\text{Level-1 pools from }\mathcal S_0)$, retaining base queues\;
        $q\leftarrow\operatorname{best}(\mathcal S_1)$\;
        \If{$\mathcal J_1(q)>0$}{
            $\mathcal S_2\leftarrow\operatorname{Top}_{B_2}(\text{Level-2 pool from }q)$\;
            $q\leftarrow\operatorname{best}(\mathcal S_1\cup\mathcal S_2)$\;
        }
    }
    $\mathcal Q\leftarrow q$\;
}
\If{feedback call with $\mathcal M_{\rm new}=\varnothing$}{
    \While{$\mathcal J_1(\mathcal Q)>0$ and iteration budget remains}{
        Search Level~1 then Level~2, excluding $\mathcal F[k]$ and retaining improving queues; stop if $\mathcal J_1=0$\;
        \If{no improvement}{
            Add current queue to $\mathcal F[k]$; expand $R,K$ within caps, or stop if caps are reached\;
        }
    }
}
\Return $\mathcal Q$\;
\end{algorithm}

\subsection{Path Planner: Execution-level CBF-QP Filter}
\label{subsec:layer2_safety}

In Section~\ref{subsec:task_formulation}, collision avoidance is imposed as a non-convex pairwise constraint through~\eqref{eq:safety constraint}. 
To enforce this requirement during execution while minimally altering the nominal motion commands, we employ a control-barrier-function-based quadratic program (CBF-QP) as a real-time safety filter. At each execution step $k$, the path planner solves the following CBF-QP.

\subsubsection{CBF-QP}
The pairwise minimum separation is $d_{ij}:=r_i+r_j$, as introduced in \eqref{eq:safety constraint}. Based on this, we define the barrier function between robots \(i\) and \(j\) as:
\begin{equation}
    b_{ij}(x[k]) := \|x_i[k] - x_j[k]\|^2 - d_{ij}^2.
    \label{eq:b}
\end{equation}
Following~\cite{ref4}, the safe states of next step are obtained by solving the convex quadratic program 
\begin{subequations}
\label{eq:cbf_qp}
\begin{align}
&\min_{\{x_j[k+1]\}_{j\in\mathcal{R}}}\quad
 \sum_{j\in\mathcal{R}}\bigl\|x_j[k+1]-x_j^{\mathrm{nom}}[k+1]\bigr\|^2
\label{eq:cbf_qp_obj}\\
&\text{s.t.}\quad
 \begin{aligned}[t]
2\bigl(x_i[k]&-x_j[k]\bigr)^\top \bigl(u_i[k]-u_j[k]\bigr)\\
&\ge -\alpha \Delta t\, b_{ij}\bigl(x[k]\bigr),~
\forall\, 1\le i<j\le N,
\end{aligned}
\label{eq:cbf_qp_cbf}\\
& \bigl\|u_j[k]\bigr\|\le v_j^{\max}\Delta t,\qquad \forall\, j\in\mathcal{R}.
\label{eq:cbf_qp_speed}
\end{align}
\end{subequations}
where $x_j^{\mathrm{nom}}[k+1]$ is the nominal trajectory driving robot $j$ toward the center of its current head task and $x_j[k+1]$ is obtained from~\eqref{eq:dynamics_problem_revised}. Constraint \eqref{eq:cbf_qp_cbf} is affine in the control inputs and preserves convexity of the QP. 

\begin{definition}[Updated predicted trajectory]
Given the safe state $x[k+1]$, regenerate $\hat{x}^{\mathrm{upd}}[k+1:H]:=\Gamma(x[k+1],\mathcal Q^\star[k])$. For comparison, advance a copy of the pre-execution state by the nominal control to $x^{\mathrm{nom}}[k+1]$ and regenerate $\hat{x}^{\mathrm{nom}}[k+1:H]$ under the same queue. Both rollouts use the same terminal time, absolute task bounds, and their respective consecutive dwell prefixes.
\end{definition}

\subsubsection{Interval safety filter}
Since \eqref{eq:cbf_qp} enforces safety only at the sampling instants, we further perform an inter-sample collision screening step. Let the candidate control returned by \eqref{eq:cbf_qp} be denoted by $u^{\mathrm{cand}}[k]$. Under zero-order hold, the continuous-time position of robot $j$ over the interval $[t\Delta t,(k+1)\Delta t]$ is approximated by
\begin{equation}
x_j(k+\lambda)=x_j[k]+\lambda\,u_j^{\mathrm{cand}}[k],
\qquad \lambda\in[0,1].
\label{eq:inter_sample_motion}
\end{equation}
The candidate control is accepted only if
\begin{equation}
\|x_i(k+\lambda)-x_j(k+\lambda)\|\ge d_{ij},
 \forall\,\lambda\in[0,1],\ \forall\, i\neq j.
\label{eq:inter_sample_safe}
\end{equation}
Otherwise, the candidate control is rejected.

\subsubsection{Escalation to the task planner}
\label{subsubsec:esclation}
Task arrivals are processed before execution. After one safe step, compare the nominal and updated predictions at the common state time $k+1$. Let $\mathbf J^{\rm nom}$ and $\mathbf J^{\rm upd}$ be $(\mathcal J_1,\mathcal J_2)$ values on the same active tasks and queue. Execution feedback is activated when
\begin{equation}
    \mathbf J^{\rm upd}>_{\rm lex}\mathbf J^{\rm nom}.
\label{eq:worse}
\end{equation}
The comparison is made only if neither branch completes a task or changes the queue; lifecycle changes are handled by the task-release rules. Thus, task arrivals are not mistaken for execution-induced degradation. Feedback invokes task-level assessment; deeper search is required when  updated $\mathcal J_1>0$, while a budget-admissible incumbent is retained otherwise.

\subsubsection{Closed-loop replanning}
\label{subsubsec:close-loop}
On escalation, the current queue is recorded in $\mathcal F[k+1]$, indexed by the decision time, to avoid regenerating unsuccessful alternatives at the same state. Level~1/2 search accepts improvements and expands its local neighborhood when necessary. The implementation allows ten search iterations and caps both $R$ and $K$ at ten. The best incumbent is retained when these limits are reached. Queue selection and safe execution are separate: each physical step is filtered once, and the clock advances before the next execution.

\begin{algorithm}[htbp]
\caption{\textsc{Two-Layer Resilient Planning Framework}}
\label{alg:two_layer_framework}
\DontPrintSemicolon
\SetKwInOut{Input}{Input}
\SetKwInOut{Output}{Output}
\Input{Initial state, task arrivals, queues, and planning parameters.}
\Output{Executed trajectory and online queue updates.}
\For{each execution step $k$}{
    Process arrivals using \textsc{TaskPlanner}; remove expired tasks and observe the current head-task samples\;
    Freeze the active tasks and selected queue $\mathcal Q^\star[k]$\;
    Advance a state copy by one nominal step to $x^{\rm nom}[k+1]$\;
    Solve the safety filter and execute exactly one step to $x[k+1]$; update task status and completion records\;
    \If{neither branch completes a task or changes the frozen queue}{
        Regenerate both predictions from time $k+1$ and compute $\mathbf J^{\rm nom},\mathbf J^{\rm upd}$\;
        \If{$\mathbf J^{\rm upd}>_{\rm lex}\mathbf J^{\rm nom}$}{
            Record $\mathcal Q^\star[k]$ in $\mathcal F[k+1]$\;
            Invoke feedback \textsc{TaskPlanner} at $k+1$ with no new tasks\;
        }
    }
    Carry updated queues and task status to the next execution step\;
}
\end{algorithm}

\paragraph{Sampled execution and relaxation acceptance.}
The implementation uses the same sampled-state transition and task-release rule in candidate rollouts and execution. The initial state is observed, and a given task is counted at most once per state time. For the current head task, the executor finds the minimum-cost endpoint witness contained in its observed consecutive in-region run. It releases that task at the first sample when the witness has $\tau\leq\bar\tau$, recording the retained endpoints and whether the completion is strict or relaxed. This earliest-acceptable-release rule can shorten dwell to serve subsequent tasks; it is a fixed heuristic, not an exhaustive optimization over dwell durations. Queue candidates are evaluated under this rule. Safety-induced departures reset the consecutive count. Completed tasks and expired tasks are removed from active-task costs; expiration occurs after $b_m$ for \texttt{within}/\texttt{cover} and after $b_m+h_m$ for \texttt{start}. Previously recorded completions remain distinct from the predicted active-task metrics.

\section{Algorithm Analysis}\label{sec:alg}
\subsection{Correctness }
\label{subsec:corr_comp_simple}
\begin{theorem}[Correctness of Task Planner]
\label{thm:task_correct}
Fix a planning call and finite search limits. Each queue returned by Algorithm~\ref{alg:task_planner} is skill-feasible and non-preemptive. At each selection, the chosen queue minimizes $(\mathcal J_1,\mathcal J_2)$ lexicographically over the evaluated, retained alternatives eligible at that selection, including the incumbent in feedback search. The call terminates after finitely many candidate evaluations.
\end{theorem}

\begin{proof}
Insertion uses skill-feasible robots and admissible positions; swaps preserve assignments and locked heads; handoffs move only eligible unstarted tasks. Hence these operations preserve admissibility. Each selection ranks its eligible retained alternatives by $(\mathcal J_1,\mathcal J_2)$, with travel distance used only to resolve ties, and feedback replaces the incumbent only by an improvement. This establishes the stated candidate-set optimality. Finite queues, bounded swap neighborhoods, and finite feedback iteration limits imply finitely many evaluations. Sequential arrivals inherit these properties.
\end{proof}

\begin{theorem}[Correctness of the Path Planner]
\label{thm:path_short}
Let
\begin{equation}
    \mathcal B := \{x \mid b_{ij}(x)\ge 0,\ \forall\, 1\le i<j\le N\},
    \label{eq:s}
\end{equation}
where $b_{ij}(x)=\|x_i-x_j\|^2-d_{ij}^2$ and
$d_{ij}=r_i+r_j$. Assume that $x[k]\in\mathcal B$, $0<\alpha\Delta t\le 1$, and each applied control satisfies \eqref{eq:cbf_qp_cbf}--\eqref{eq:cbf_qp_speed}, passes the interval safety check \eqref{eq:inter_sample_safe}, and is implemented under zero-order hold. Then:
\begin{enumerate}
    \item $x[t]\in\mathcal B$ for all sampling instants $t\ge k$;
    \item collision avoidance is guaranteed over every inter-sample interval $[t\Delta t,(t+1)\Delta t]$.
\end{enumerate}
\end{theorem}

\begin{proof}
From~\eqref{eq:b}, the dynamics~\eqref{eq:dynamics_problem_revised}, and the CBF constraint~\eqref{eq:cbf_qp_cbf}, we have
\[
\begin{aligned}
b_{ij}(x[k+1])
&= \|x_i[k]-x_j[k]+u_i[k]-u_j[k]\|^2-d_{ij}^2 \\
&= b_{ij}(x[k]) + \|u_i[k]-u_j[k]\|^2\\
&\quad + 2(x_i[k]-x_j[k])^\top (u_i[k]-u_j[k]).
\end{aligned}
\]
If $b_{ij}(x[t])\ge 0$ and $0<\alpha\Delta t\le 1$, then $b_{ij}(x[t+1])\ge 0$. By induction, $\mathcal B$ is forward invariant at all sampling instants.
Under zero-order hold, the inter-sample motion follows~\eqref{eq:inter_sample_motion}. Since only controls satisfying~\eqref{eq:inter_sample_safe} are executed, collision avoidance also holds over each interval $[t\Delta t,(t+1)\Delta t]$.
\end{proof}

\paragraph{Feasibility}
For the first-order model and constraints in \eqref{eq:cbf_qp}, every safe state admits $u_j=0$ for all robots: the speed bounds hold and $0\geq-\alpha\Delta t\,b_{ij}(x[k])$. Zero control also satisfies the interval safety check. Thus dense configurations alone do not destroy mathematical feasibility, and a stationary safe control remains available. The safety filter preserves separation, while mission-level replanning addresses temporal performance and task progress.

\begin{proposition}[Execution-feedback consistency]
\label{prop:closed_loop_exclusion}
For a valid same-task, same-queue comparison at $k+1$, condition~\eqref{eq:worse} activates feedback assessment and records the executed queue in $\mathcal F[k+1]$. If the updated $\mathcal J_1>0$, this memory excludes that queue from newly generated feedback alternatives at the same decision time; the incumbent remains available for fallback.
\end{proposition}
\begin{proof}
Algorithm~\ref{alg:two_layer_framework} evaluates both branches at $k+1$ under the frozen mission and queue, and records the queue precisely when \eqref{eq:worse} holds. Algorithm~\ref{alg:task_planner} then filters generated feedback alternatives using $\mathcal F[k+1]$, while retaining the incumbent until an improvement is found.
\end{proof}

\subsection{Complexity Analysis}
Let $n_j=|Q_j[k]|$. For one new task $m$, Level~0 generates at most $\sum_{j\in\mathcal R_{c_m}}(n_j+1)$ insertions. A swap neighborhood of depth $R$ in a window of length $W$ has at most $\mathcal O(W^R)$ sequences before duplicate removal and neighborhood caps. Handoff of $V$ eligible tasks generates at most $\mathcal O(V\sum_j(n_j+1))$ alternatives per base queue. The budgets $B_0,B_1,B_2$ bound retained pools, while the raw pools are scored before pruning.

For an entire planning call, let $P_\ell$ be the size of its $\ell$th scored pool, $E_k$ the total number of candidate evaluations, $G_k$ the queue-generation cost, and $C_{\rm eval}$ the cost of one full nominal rollout and TR evaluation. Then
\begin{equation}
\!\!\!T_{\rm task}(k)=\mathcal O\!\left(
G_k+E_k C_{\rm eval}+\sum_\ell P_\ell\log(1+P_\ell)
\right).\!\!\!
\label{eq:task_complexity}
\end{equation}
Here $C_{\rm eval}$ depends on the prediction length, robot count, and active tasks; candidates use full rollouts rather than suffix-only timing updates. This accounting covers both sequential arrivals and feedback calls with no arrivals. Longer queues enlarge insertion and handoff pools; retained budgets, neighborhood caps, and the iteration limit control search propagation.The execution-layer convex safety program has $2N$ decision variables and $\mathcal O(N^2)$ pairwise constraints. 

Table~\ref{tab:runtime} reports measured complete-step computation times across team sizes, including planning and execution-layer overhead in the case studies.


\section{Case Study}
\label{sec:results}
Experiments use $\Delta t=1$, $\alpha=0.8$, Python/CVXPY, and CLARABEL. Completion means acceptance of a consecutive dwell witness within $\bar\tau$, distinct from strict satisfaction over the full trace. Independent checks verify skills, temporal witnesses, speeds, and continuous-motion pairwise separation.

\subsection{Task allocation with collision avoidance and TR}
\label{subsec:case1_feedback}
Three robots start at $(5,25)$, $(5,40)$, and $(70,55)$, with speeds $4,6,4$ and radius $1.2$. Their skill sets are $\mathcal C_1=\{c_0,c_1\}$, $\mathcal C_2=\{c_0,c_2\}$, and $\mathcal C_3=\{c_1,c_2\}$. All target radii are $4$. The original tasks arrive in three batches, with absolute-time specifications as follows.

$k=0$: $
\phi_1=\bigvee\nolimits_{j\in\{1,3\}}\mathbf F_{[0,18]}\mathbf G_{[0,4]}\mu_{A_1,j}, 
\phi_2=\bigvee\nolimits_{j\in\{2,3\}}$ $\mathbf F_{[0,12]}\mathbf G_{[0,5]}\mu_{A_2,j}, 
\phi_9=\bigvee\nolimits_{j\in\{1,2\}}\mathbf F_{[0,12]}\mathbf G_{[0,5]}\mu_{A_9,j}.
$

$k=8$:
$
\phi_3=\bigvee\nolimits_{j\in\{2,3\}}\mathbf F_{[8,16]}\mathbf G_{[0,3]}\mu_{A_3,j}, 
\phi_4=\bigvee\nolimits_{j\in\{2,3\}}$ $\mathbf F_{[8,28]}\mathbf G_{[0,3]}\mu_{A_4,j}, 
\phi_7=\bigvee\nolimits_{j\in\{1,2\}}\mathbf F_{[8,18]}\mathbf G_{[0,3]}\mu_{A_7,j}.
$

$k=20$:
$
\phi_5=\!\bigvee\nolimits_{j\in\{1,3\}}\mathbf F_{[20,30]}\mathbf G_{[0,6]}\mu_{A_5,j},
\phi_6=\!\bigvee\nolimits_{j\in\{2,3\}}$ $\mathbf F_{[20,24]}\mathbf G_{[0,6]}\mu_{A_6,j},
\phi_8=\bigvee\nolimits_{j\in\{1,2\}}\mathbf F_{[20,25]}\mathbf G_{[0,10]}$ $\mu_{A_8,j}.
$

The centers, ordered by task index, are $  
(g^{A_1},g^{A_2},g^{A_3})=((60,42),(39,32),(26,22)), ~
(g^{A_4},g^{A_5},g^{A_6})=((58,12),$ $(50,20),(55,25)),~
(g^{A_7},g^{A_8},g^{A_9})=((46,18),(68,18),$ $(34,10)).$  
Here the upper $\mathbf F$ bound is the latest nominal anchor, not a completion deadline; TR acts only on the inner $\mathbf G$ interval. We use $H=40$, $(B_0,B_1,B_2)=(40,30,20)$, $R=5$, $K=3$, $\gamma_G=1$, and $\bar\tau=0.2$, and record 60 steps.

\begin{figure}[t]
\centering
\includegraphics[width=\linewidth]{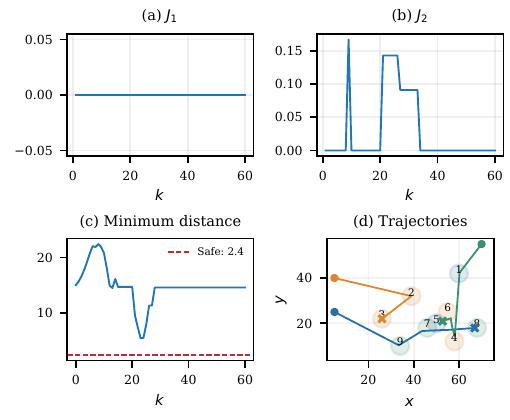}
\caption{Case I: active-task $J_1$, $J_2$, minimum sampled center distance (dashed: safety threshold $2.4$), and robot trajectories.}
\label{fig:case1_results}
\end{figure}

\begin{figure}[t]
\centering
\includegraphics[width=\linewidth]{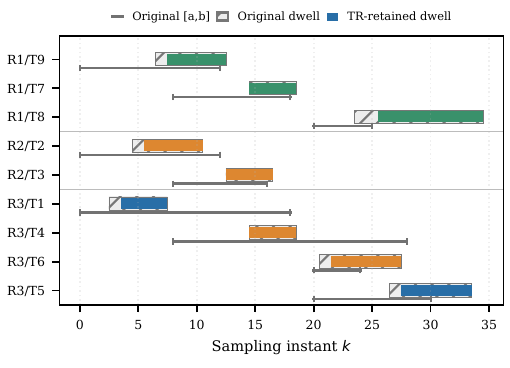}
\caption{Case I allocation grouped by robot. Gray lines: original start windows; hatched blocks: original dwell at selected anchors; colored blocks: TR-retained samples.}
\label{fig:case1_windows}
\end{figure}

All nine tasks are accepted (Fig.~\ref{fig:case1_results}); Fig.~\ref{fig:case1_windows} shows their allocation. Task~8, for example, uses anchor $24$ and shrinkages $(2,0)$: its nine retained samples $[26,34]$ have cost $2/11\approx0.182$, although the original eleven-sample formula is not strictly satisfied.

The maximum safety correction is $0.700$ and the minimum continuous-motion surface separation is $2.676>0$, confirming inter-robot avoidance; no static obstacles are modeled. With identical inputs but $\bar\tau=0$, Task~8 fails (8/9 accepted). At $\bar\tau=0.2$, six tasks are relaxed at release and six original formulas hold over the full trace; post-release residence explains the different classifications. Thus TR improves budget-admissible completion, not strict satisfaction. No safety-feedback escalation occurs, and No-feedback also accepts 9/9: this case does not establish a feedback benefit.

\subsection{Case II: Larger teams \& multi-instance completion rates}
\label{subsec:case2_multistage}
We consider $N\in\{3,6,12,20\}$ robots and $M=2N$ tasks, with one batch of $N$ tasks at each of $k=0$ and $k=12$. Robots have speed limit $2.5$, radius $0.6$, and alternating service skills $c_1,c_2$ (in addition to $c_0$); target radii are $0.7$ and $h=2$. The planning parameters are $H=28$, $(B_0,B_1,B_2)=(12,8,8)$, and $R=K=2$, with 28 execution steps. In the mixed-task setting, even zero-based task indices use the within form and odd indices use the cover form. The former has window $[s,d+2]$ and the latter $[d,d+2]$, where $s$ is the batch arrival and $d$ is specified below. Both use $\gamma_G=1$; the relaxed setting uses $\bar\tau=1/3$.

\begin{figure}[t]
\centering
\includegraphics[width=\linewidth]{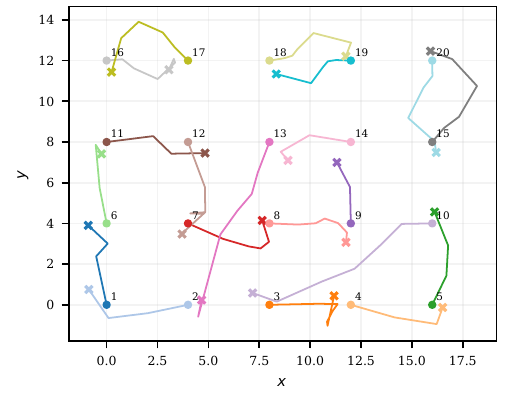}
\caption{Case II trajectories (Proposed, stress, seed 201): 20 robots and 40 accepted tasks. Dots and crosses indicate initial and final positions; numbers identify robots.}
\label{fig:case2_assignment}
\end{figure}

Robots are initially placed on a rectangular grid. In the normal setting, the spacing is $12$, each target is its corresponding initial grid point plus $(4,0)$ and an independent uniform perturbation in $[-3,3]^2$, and $d=s+10$. In the stress setting, spacing is $4$, targets are perturbed reverse-order grid points with perturbations in $[-1,1]^2$, and $d=s+5$. These are distinct geometry/window families, rather than an experiment isolating robot count alone. The 20-robot, 40-task stress instance with the first predefined seed, 201, is used to display the larger-team trajectories (Fig.~\ref{fig:case2_assignment}); all 40 tasks are accepted within budget in this instance.
For the illustrated $N=20$ stress instance, representative original specifications are
$
\phi_1=\bigvee\nolimits_{j\in\mathcal R_{c_1}}\mathbf F_{[0,5]}\mathbf G_{[0,2]}\mu_{A_1,j}, 
\phi_2=\bigvee\nolimits_{j\in\mathcal R_{c_2}}\mathbf F_{[5,5]}\mathbf G_{[0,2]}\mu_{A_2,j},
\phi_{21}=\bigvee\nolimits_{j\in\mathcal R_{c_1}}\mathbf F_{[12,17]}\mathbf G_{[0,2]}$ $\mu_{A_{21},j},
\phi_{22}=\bigvee\nolimits_{j\in\mathcal R_{c_2}}\mathbf F_{[17,17]}\mathbf G_{[0,2]}\mu_{A_{22},j}.
$
Tasks 1 and 21 are within-window tasks; Tasks 2 and 22 cover their full windows. The first pair arrives at $k=0$ and the second at $k=12$; the remaining tasks follow the same indexed construction. Here $\mathcal R_{c_1}=\{1,3,\ldots,19\}$ and $\mathcal R_{c_2}=\{2,4,\ldots,20\}$.

No-feedback disables execution-driven replanning but retains arrival planning and diagnostic scoring. Greedy appends EDF-ordered arrivals to skill-feasible queues using estimated earliest completion; all methods share the safety filter. All seeds 201--210 are retained. The 720 runs comprise three profiles (legacy strict, mixed strict/relaxed), two scene families, four sizes, ten seeds, and three methods. Table~\ref{tab:completion} reports mixed relaxed results and the paired mixed strict Proposed baseline.

\begin{table}[t]
\centering
\caption{Stress setting: accepted-task percentage, mean $\pm$ sample SD over ten seeds. No-TR is Proposed with $\bar\tau=0$; other columns use $\bar\tau=1/3$.}
\label{tab:completion}
\setlength{\tabcolsep}{3pt}\footnotesize
\begin{tabular}{rcccc}
\toprule
$N$ & Proposed & No-feedback & Greedy & No-TR\\
\midrule
3 & $100\pm0$ & $100\pm0$ & $100\pm0$ & $100\pm0$\\
6 & $96.67\pm7.03$ & $96.67\pm7.03$ & $98.33\pm5.27$ & $93.33\pm11.65$\\
12 & $92.08\pm2.37$ & $91.25\pm4.14$ & $82.92\pm6.65$ & $86.25\pm6.23$\\
20 & $95.75\pm3.55$ & $94.25\pm3.13$ & $85.50\pm4.53$ & $88.25\pm5.01$\\
\bottomrule
\end{tabular}
\end{table}

All methods reach 100\% in normal mixed-task scenes. Under stress at $N=20$, Proposed reaches 95.75\%, versus 88.25\% without TR, 94.25\% without feedback, and 85.50\% for Greedy. Greedy leads at $N=6$, where Proposed ties No-feedback. These are distribution-specific results, not unrestricted generalization or significance claims.

\subsection{Computation time and validation}
\begin{table}[t]
\centering
\caption{Complete-step wall times (ms) for mixed relaxed Proposed, pooled over both scene families and ten seeds: 560 steps per team size.}
\label{tab:runtime}
\begin{tabular}{rrrr}
\toprule
$N$ & Mean & 95th percentile & Maximum\\
\midrule
3 & 20.20 & 29.69 & 57.61\\
6 & 22.51 & 44.18 & 72.55\\
12 & 37.29 & 181.66 & 287.73\\
20 & 84.07 & 768.35 & 948.56\\
\bottomrule
\end{tabular}
\end{table}

Table~\ref{tab:runtime} reports complete-step wall times from serial desktop runs. All measured mixed relaxed Proposed steps are below 1~s (maximum $948.56$~ms). This is not a hard real-time guarantee: legacy strict and mixed strict maxima reach $1419.04$ and $1668.54$~ms. No-feedback timings still include diagnostic scoring.

All 720 runs pass independent witness and motion checks; all 20,160 safety solves succeed. Snapshots, parameters, seeds, per-task records, and all outcomes are retained. Reported deviations are sample standard deviations, not confidence intervals.

\section{Conclusion}
\label{sec:conclusion}
This paper presented a reactive two-layer framework for heterogeneous multi-robot systems executing online missions under STL specifications. At the mission level (task planner), a temporal-relaxation (TR) metric quantifies bounded dwell-window shrinkage under fixed outer temporal bounds and supports budget-aware replanning via lexicographic optimization of the TR-based objectives $(\mathcal{J}_1,\mathcal{J}_2)$ over a bounded neighborhood of queue updates (insertion, bounded reordering, and handoff). At the execution level (path planner), safety is guaranteed by a CBF-QP filter that enforces inter-robot collision avoidance while remaining minimally invasive to nominal controls. The closed-loop coupling between the two layers enables timely assessment and queue adaptation under task arrivals and safety-induced temporal degradation, yielding resilient performance under dynamic missions. Future work will extend the framework to more general robot dynamics and environments with  dynamic obstacles.


 \bibliography{reference.bib}
 \bibliographystyle{ieeetr}

\end{document}